# Cybersecurity Resilience and Inclusive Growth in Women-Led SMEs: The Roles of AI Adoption and Digital Social Innovation

**Tahereh Hasani**

Department of Management, Gordon S. Lang School of Business and Economics,
University of Guelph, Guelph, Ontario, Canada
Email: htahereh@uoguelph.ca

## Abstract

### Purpose

This study examines how women-led small and medium-sized enterprises (SMEs) translate digital investments into inclusive firm performance. It investigates whether cybersecurity resilience is associated with the relationship between artificial intelligence (AI) adoption, digital social innovation (DSI), and inclusive growth, and whether institutional support and digital culture condition the technology-to-resilience pathway.

### Design/methodology/approach

The analysis uses 158 survey responses from owners or co-owners of Canadian women-led SMEs in digitally intensive sectors. The study proposes a moderated-mediation model and reports covariance-based structural equation modeling (CB-SEM), mediation-related estimates, and interaction analyses.

### Findings

AI adoption and DSI are positively associated with cybersecurity resilience, which in turn is positively related to inclusive growth. The reported interaction coefficients are consistent with stronger technology-to-resilience relationships at higher levels of institutional support and digital culture. The evidence suggests a potential value-enabling role for cybersecurity resilience, although the indirect and conditional indirect effects cannot be fully assessed from the reported statistics alone.

### Research limitations/implications

The cross-sectional design and reliance on single-informant reports limit causal inference. Inconsistent model-fit statistics and incomplete reporting of indirect effects and interaction models also constrain interpretation. Future research should use longitudinal, multi-source designs and examine additional sectors and countries.

### Practical implications

Managers should treat cybersecurity resilience as a strategic investment bundled with AI and DSI initiatives, supported by incident-to-learning routines and security mindfulness embedded in daily practices. Ecosystem actors can strengthen women-led SME outcomes by providing targeted support (training, advisory services, shared cybersecurity resources) that lowers barriers to resilience-building.

### Social implications

Strengthening cybersecurity resilience may help women-led SMEs sustain digital transformation and participation in digitally mediated markets, supporting inclusive growth and reducing vulnerabilities associated with resource constraints.

## Originality/value

The study conceptualizes cybersecurity resilience as a value-enabling capability linking AI adoption and digital social innovation to inclusive growth in women-led SMEs. It examines institutional support and digital culture as potential boundary conditions for this relationship.

## 1. Introduction

Women-led small and medium-sized enterprises (WSMEs) are important contributors to employment, local economic development, and social inclusion. However, women entrepreneurs continue to face structural and institutional constraints that can limit access to financial resources and entrepreneurial opportunities (Brush et al., 2009). SMEs also encounter barriers to digital transformation, including financial constraints, limited digital skills, and cybersecurity challenges (OECD, 2021). These constraints are relevant to policy efforts supporting gender equality and inclusive economic growth, particularly within the Sustainable Development Goals. In this study, WSMEs refer to Canadian SMEs owned or co-owned by women, consistent with the sample eligibility criteria.

Two interrelated digital pathways—artificial intelligence (AI) adoption and digital social innovation (DSI)—offer promise for resource-constrained WSMEs. AI applications such as predictive analytics, automation, and personalized customer engagement can enhance operational efficiency and responsiveness to market changes. In parallel, DSI—collaborative, community-oriented innovation enabled by digital platforms—can help SMEs address social problems while building sustainable business value. Together, AI and DSI can support inclusive business models by widening access, tailoring offerings to underserved groups, and strengthening stakeholder engagement.

However, digitalization also exposes WSMEs to heightened cyber risk. SMEs often operate with limited security budgets, informal processes, and low cybersecurity maturity, which increases vulnerability to attacks that can rapidly erode trust, disrupt operations, and threaten survival. Paradoxically, the same technologies that enable growth may amplify exposure: broader digital integration expands the attack surface, and AI-enabled tools may be costly or complex to implement without adequate organizational capabilities. As a result, cybersecurity resilience—the capability to anticipate, withstand, respond to, and recover from cyber threats—becomes a strategic requirement for WSMEs seeking sustainable and inclusive digital growth.

Despite this practical urgency, the literature leaves important questions unanswered. First, many studies examine technology–performance links without clarifying how digital investments are converted into durable outcomes under cyber risk. This omission is consequential because cybersecurity resilience may operate as a value-enabling capability rather than merely a defensive function. Second, women-led enterprises remain underexamined in research on digital transformation and cybersecurity, even though gendered resource constraints may shape both adoption choices and the capacity to manage cyber threats. Third, contextual conditions that may strengthen—or weaken—the conversion of digital initiatives into resilience and inclusive outcomes, such as institutional support and a firm’s digital culture, have rarely been tested in an integrated model.

We address these gaps by theorizing a conversion mechanism: AI adoption and DSI create inclusive value for WSMEs to the extent that they build cybersecurity resilience, which in turn enables firms to sustain digital operations and protect stakeholder trust. In this view, cybersecurity resilience is not simply a cost center; it is the capability that allows resource-constrained firms to realize and protect the benefits of digital innovation. We further argue that the strength of this conversion depends on (a) institutional support (e.g., programs, training, guidance, and ecosystem resources that reduce capability barriers) and (b) digital culture (shared norms and practices that encourage secure and effective digital use). Drawing primarily on dynamic capabilities theory, with the Technology–Organization–Environment (TOE) framework and the Unified Theory of Acceptance and Use of Technology (UTAUT) as contextual foundations, we propose a moderated-mediation model linking AI adoption and DSI to inclusive growth through cybersecurity resilience. Institutional support and digital culture are proposed as boundary conditions.

Accordingly, this study is guided by three research questions:

1. How are AI adoption and digital social innovation (DSI) associated with cybersecurity resilience in women-led SMEs?

2. Does cybersecurity resilience mediate the relationship between these digital investments and inclusive growth?

3. Do institutional support and digital culture moderate the relationships between AI adoption and DSI and cybersecurity resilience?

This research contributes to small business and entrepreneurship research in three ways. First, it reframes cybersecurity resilience as a value-enabling capability that helps women-led SMEs convert digital investments into inclusive outcomes under risk. Second, it advances gender-sensitive insight into digital transformation by examining women-led SMEs as a context where resource constraints make cyber resilience especially consequential. Third, it integrates technological, organizational, and environmental boundary conditions by examining whether institutional support and digital culture strengthen the technology-to-resilience associations.

Section 2 reviews the literature and develops the hypotheses. Section 3 describes the research design. Section 4 reports the results. Section 5 discusses the findings, theoretical and practical implications, limitations, and future research directions.

# 2. Literature Review and Hypotheses Development

## 2.1. Theoretical foundations: Cybersecurity resilience as a conversion capability

Digital transformation presents a problem of value realization for women-led small and medium-sized enterprises (WSMEs). Acquiring a technology does not ensure that its potential benefits survive implementation failures, cyber incidents, or changes in organizational conditions. The distinction is especially consequential for smaller firms, in which the same people may oversee commercial operations and information security. A disruption can consume resources that would otherwise support innovation or inclusive business activities. We refer to this tension as a digital conversion gap: the difference between the value a digital initiative makes possible and the value a firm can sustain under cyber risk.

Dynamic capabilities theory provides the principal explanation for this gap. It distinguishes the reconfiguration of organizational resources under changing conditions from the routine execution of existing activities (Teece et al., 1997; Teece, 2007). In our framework, AI adoption and digital social innovation (DSI) represent distinct forms of digital engagement. Cybersecurity resilience is the proposed capability through which firms preserve and adapt the activities supported by those investments. Institutional support and digital culture are external and internal conditions, respectively, that may facilitate capability development. This framework therefore locates resilience within post-adoption value realization rather than treating the acquisition of digital tools as a sufficient condition for performance.

Cybersecurity resilience is conceptually distinct from the absence of cyber incidents. Cyber-resilient systems are designed to manage adverse conditions while maintaining or restoring critical functions and adapting to changed circumstances (Ross et al., 2021). At the firm level, this requires decisions about which services must continue, how resources are redeployed during a disruption, and how the organization revises routines afterward. In dynamic capability terms, sensing involves recognizing emerging dependencies and threats; seizing involves committing resources to an appropriate response; transforming entails revising routines and infrastructure in light of experience. Routine safeguards such as backups are valuable operational capabilities, but their existence alone does not demonstrate a dynamic capability. Our theoretical interpretation concerns the firm's capacity to learn and reconfigure when conditions change. The survey-based construct is a reported proxy for this capacity, rather than an observation of recovery during an actual incident.

Related research provides an important foundation. Al-Somali et al. (2024) examined cybersecurity systems, resilience, organizational culture, and sustainable performance in Saudi SMEs. Singh et al. (2025) connected cyber resilience to innovation capabilities and sustainable business excellence, while Ode et al. (2025) examined resilience in relation to social capital, AI readiness, and value construction. These studies establish that the broader connection between security capabilities and organizational value is already an active research area. Our contribution is narrower: we distinguish two forms of digital engagement, examine resilience as a proposed intermediate capability, and extend the outcome to inclusive firm performance in a Canadian WSME setting.

A gender-aware entrepreneurship perspective explains the relevance of this setting without assuming that women entrepreneurs constitute a homogeneous group. Brush et al. (2009) highlight how access to resources is embedded in household, institutional, and wider environmental conditions. Latif et al. (2026) further emphasize variation across stages of women's digital entrepreneurship. Recent Canadian evidence indicates that cybersecurity and privacy concerns are more frequently reported as barriers to AI use among women-owned businesses than among private-sector businesses overall (Carpino et al., 2026). These contextual findings motivate attention to complementary resources, although they do not establish that the mechanisms in our model differ by gender. Because the study includes only WSMEs, it cannot estimate a gender-specific differential effect or compare women-led and men-led firms. Instead, it examines how capability formation and inclusive performance are associated within a theoretically relevant population.

The Technology–Organization–Environment (TOE) framework (Tornatzky & Fleischer, 1990) situates technological opportunities within organizational and environmental conditions. The Unified Theory of Acceptance and Use of Technology (UTAUT; Venkatesh et al., 2003) provides background on individual technology acceptance, including facilitating conditions. These perspectives help explain the setting in which digital practices emerge, but neither is directly tested as a complete model here. Because our unit of analysis is the firm and our focal question concerns value after adoption, dynamic capabilities theory supplies the primary explanatory logic. Inclusive firm performance remains the outcome of interest; it encompasses the inclusion-oriented practices and economic outcomes specified in Section 2.10.

## 2.2 AI adoption and inclusive growth (H1)

AI adoption can expand the range of decisions and activities a small firm can undertake. For example, demand forecasting may help allocate scarce inventory, language tools may make services accessible to a wider customer base, and automated administrative work may release staff time for customer-facing activities. These examples illustrate plausible pathways rather than capabilities measured separately in the present study. Evidence on AI capability and firm performance emphasizes the importance of coordinating technical resources with organizational resources (Mikalef & Gupta, 2021). Research on AI assimilation similarly examines organizational and customer agility as mechanisms connecting AI use to performance (Wamba, 2022).

For WSMEs, the proposed inclusion-related benefit rests on whether the resulting capacity is deployed toward participation, equitable employment practices, or services for previously underserved customers. Hasani (2026) reports that the innovation returns associated with generative AI adoption in SMEs vary with ethical governance practices, underscoring the conditional character of digital value. The present construct concerns AI more broadly, and innovation performance is distinct from inclusive firm performance. Efficiency gains could instead be used exclusively to reduce costs, and poorly designed systems could introduce discriminatory decisions or exclude customers with limited digital access. We nevertheless expect a positive association on average where AI enables firms to extend service reach and redirect capacity toward inclusion-oriented activities. This expectation does not imply that every implementation is beneficial or that the direct relationship must remain positive under all conditions.

*H1: AI adoption is positively associated with inclusive firm performance.*

## 2.3 Digital social innovation (DSI) and inclusive growth (H2)

DSI differs from general digital adoption because the use of digital technology is organized around addressing social needs. Suseno and Abbott (2021) examine how women entrepreneurs use digital technology to create opportunities in response to individual and structural challenges. Buck et al. (2025) develop a framework for understanding the conditions under which DSI succeeds, highlighting the need to organize digital innovation around its intended outcomes. For the present study, the relevant implication is that DSI can connect firms with the people whose needs their offerings are intended to address.

Such engagement may improve the fit between products and underserved customers' circumstances. Collaborative design can reveal accessibility barriers that a firm would not otherwise recognize, while digital coordination may enable participation by suppliers and community partners outside established commercial networks. When these activities are incorporated into economically viable offerings, social engagement may contribute to the inclusion-related and financial dimensions of the outcome. This pathway differs from H1: the principal mechanism is access to stakeholder knowledge and joint problem-solving rather than the automation or analytical augmentation of an existing task. Collaboration also imposes coordination costs, and pursuing a social objective does not necessarily produce revenue. DSI may nevertheless be positively associated with inclusive performance when engagement is translated into durable products, services, and participation opportunities.

*H2: Digital social innovation is positively associated with inclusive firm performance.*

## 2.4 AI adoption and cybersecurity resilience (H3)

AI adoption may contribute to cyber resilience through changes in organizational information processing and operational routines. The first mechanism concerns visibility. Integrating AI applications into business workflows can prompt firms to identify data dependencies and map access to critical information. The second concerns the ability to respond: where AI is applied to security-related tasks, it may help staff prioritize alerts or recognize irregular activity. The third concerns organizational learning. AI-supported analysis of operational records may help identify recurring weaknesses, which can inform changes to access arrangements and recovery procedures. These mechanisms illustrate the sensing and reconfiguration processes described by dynamic capabilities theory (Teece, 2007). They are possible uses of AI, not a claim that every respondent deployed AI for cybersecurity.

An opposing mechanism is equally relevant. Greater reliance on AI may increase dependence on external providers, introduce new data flows, or create uncertainty about the integrity of outputs and responsibilities for failures. The AI Risk Management Framework explicitly treats trustworthiness as a risk-management concern throughout AI development and use (Tabassi, 2023). AI capability must therefore be distinguished from cyber resilience; a sophisticated AI application can coexist with weak recovery arrangements. Hasani and Mohammadi (2026) provide adjacent evidence from female-led cybersecurity startups, linking cybersecurity innovation practices and privacy assurance to organizational trust in generative AI. That outcome is trust, not recovery capacity, and the finding does not directly establish H3.

We predict a positive association because AI adoption can create incentives and opportunities to improve the information and routines that underpin resilience. In smaller firms, those complementary improvements may be especially useful when specialist capacity is limited. The direction remains an empirical question: if the increase in exposure outpaces the development of protective and adaptive routines, the relationship may be weaker or even negative. The moderators introduced below address some conditions under which the anticipated capability-building pathway may be more likely to operate.

*H3: AI adoption is positively associated with cybersecurity resilience.*

## 2.5 Digital social innovation and cybersecurity resilience (H4)

DSI provides a different route to cybersecurity resilience. Smaller firms engaged in digitally mediated collaboration may gain access to knowledge that is costly to acquire independently. For instance, a firm working with a community organization and a technology partner may encounter requirements for data stewardship, continuity of service, or clear incident responsibilities. Learning how partners manage these requirements can inform the firm's own routines. Collaboration can also reveal operational dependencies that are difficult to identify when a firm considers its systems in isolation.

The social capital literature offers relevant, but indirect, evidence. Ode et al. (2025) find that shared understanding within networks is associated with cyber resilience; they also show that the relationships differ across dimensions of social capital. DSI is not identical to social capital: it is a form of innovation directed toward social objectives, and not every DSI initiative produces meaningful knowledge exchange. The proposed link therefore depends on whether firms convert insights acquired through collaboration into security practices. Shared understandings about acceptable data use may inform preventive measures, while knowledge of alternative partners and resources may support adaptation during disruption.

Collaboration can also increase vulnerability. New interfaces, shared data and third-party services may create additional dependencies, and a partner's weak security practices may affect the focal firm. DSI should consequently not be understood as a security intervention in its own right. We anticipate that, on balance, access to complementary knowledge and coordinated problem-solving will be associated with stronger cyber resilience when firms incorporate what they learn into their operations. This is an extension from the literature on DSI and network resources to the specific resilience construct examined here. It remains plausible that ungoverned collaboration yields the opposite relationship.

*H4: Digital social innovation is positively associated with cybersecurity resilience.*

## 2.6 Cybersecurity resilience and inclusive growth (H5)

Cyber resilience may be particularly valuable when firms pursue outcomes that depend on the continuous availability and credibility of digital services. An interruption to scheduling, payment, or communication can affect access to services as well as revenue. The consequences may be more consequential for stakeholders who have few alternative providers or limited ability to navigate disruptions. Resilient arrangements can help a firm maintain essential functions and restore them after an incident, thereby preserving the conditions on which inclusion-oriented activities depend. This proposed pathway follows the risk-management emphasis on preserving critical functions in cyber-resilient systems (Ross et al., 2021).

Existing research links resilience to broader business outcomes. Al-Somali et al. (2024) investigate resilience in the relationship between organizational cybersecurity systems and sustainable performance, and Singh et al. (2025) report a positive association between cyber resilience and innovation capabilities within a model of sustainable business excellence. Neither study establishes that resilience improves wage equity or participation by underrepresented groups. We extend the underlying continuity argument to those inclusion-oriented outcomes: fewer disruptions and better recovery may preserve managerial time, financial resources, and reliable channels of participation. A firm may then have greater scope to maintain its commitments to employees, customers, and community partners.

The relationship is not automatic. Cybersecurity expenditure can displace investments in accessibility or workforce development, particularly when resources are scarce. Resilience is also insufficient to make a firm's strategy inclusive if its objectives are exclusively commercial. Our expectation concerns firms' ability to sustain activities that support inclusive performance, not an inherent social benefit of technical security. Thus, resilience should be positively associated with inclusive firm performance insofar as it protects and enables the organizational activities through which inclusive outcomes are realized.

*H5: Cybersecurity resilience is positively associated with inclusive firm performance.*

## 2.7 The mediating role of cybersecurity resilience (H6 & H7)

The mediation logic follows from the separation between the value a digital initiative could create and the capability required to sustain it. AI and DSI can be associated with inclusive outcomes through several pathways; the model retains direct relationships to reflect the possibility that benefits arise independently of cybersecurity resilience. The indirect relationships concern the specific route through the capacity to preserve, restore, and adapt operations under cyber risk. This is a proposed organizational process, distinct from the statistical evidence required to demonstrate an indirect association.

For AI adoption (H6), the starting point is the potential to improve decisions and expand operational capacity. As AI becomes more integrated into a firm's activities, dependencies on data integrity, service availability, and suitable recovery arrangements can become more consequential. A firm that develops complementary resilience routines may be better positioned to retain the benefits of AI-supported services when those dependencies are disrupted. Research on AI-related business value illustrates how intermediate organizational capabilities can matter for performance (Wamba, 2022), and Hasani (2026) examines ethical governance as a condition of GenAI-related innovation returns. Neither study tests our proposed cyber-resilience mediation pathway. The present hypothesis therefore extends the capability-based explanation to the preservation of inclusion-oriented value under cyber risk.

For DSI (H7), the starting point is digitally enabled collaboration with stakeholders. Network relationships can create opportunities to share expertise, coordinate services and access alternative resources. If such opportunities inform resilience arrangements, a firm may be better able to sustain collaborative offerings during a disruption. The related evidence in Ode et al. (2025) supports examining cyber resilience alongside network resources but also suggests that the relevant relationships vary across dimensions of social capital. Our hypothesis is distinct because DSI is the focal antecedent and inclusive performance is the outcome. The proposed mediation is not evidence that all benefits of collaboration require cybersecurity resilience.

Together, these arguments specify two theoretically distinguishable indirect paths. The model does not require complete mediation, nor does it establish which indirect path is stronger. Because the available survey data are cross-sectional, statistical indirect effects would be consistent with the proposed mechanism but would not establish temporal ordering or causal mediation. Reverse relationships remain possible, including the possibility that higher-performing firms have greater capacity to invest in resilience. Subject to these qualifications, we propose:

*H6: Cybersecurity resilience mediates the relationship between AI adoption and inclusive firm performance.*

*H7: Cybersecurity resilience mediates the relationship between digital social innovation and inclusive firm performance.*

## 2.8 The moderating role of institutional support (H8 & H9)

Institutional support comprises the external assistance available to firms for developing digital capabilities. Its theoretical relevance lies in changing the cost and feasibility of organizational responses. SMEs often face gaps in financing, digital skills and access to specialized advice; public and ecosystem interventions can address some of these constraints (OECD, 2021). Gender-aware entrepreneurship research also emphasizes the institutional conditions surrounding access to business resources (Brush et al., 2009). The moderator in this study is therefore the reported availability of support, not a direct measure of the effectiveness of a particular policy or program.

For AI adoption (H8), external assistance may help firms identify cybersecurity implications of a deployment before it becomes essential to operations. Access to technical advice, affordable assessments or training can translate awareness of an AI-related vulnerability into practical changes to data handling and recovery plans. At lower support levels, a firm may recognize an exposure yet lack the means to address it. This creates a plausible complementarity: similar levels of AI adoption can be associated with different levels of resilience depending on the resources available to implement safeguards. The hypothesis concerns a change in the strength of the AI–resilience association, not merely an independent benefit from receiving support.

*H8: Institutional support positively moderates the relationship between AI adoption and cybersecurity resilience.*

For DSI (H9), institutional support may work primarily through access to suitable partners and shared organizational resources. An intermediary can connect a small firm to technical specialists, assist with partner coordination or provide guidance for secure data exchange. Such support may reduce the burden of negotiating arrangements independently and make it more feasible to incorporate lessons from collaboration into resilience routines. Without these resources, additional partnerships may increase the firm's security obligations without expanding its capacity to meet them. This pathway differs from H8 because its emphasis is on governing interorganizational dependencies rather than supporting the deployment of AI within the firm. Institutional support is expected to strengthen the DSI–resilience association when it is relevant to the firm's collaborative activities; generic support that does not address these needs may have little effect.

*H9: Institutional support positively moderates the relationship between digital social innovation and cybersecurity resilience.*

## 2.9 The moderating influence of digital culture (H10 & H11)

Digital culture represents shared organizational norms about how digital technologies are used, evaluated, and incorporated into work. Evidence from SMEs connects digital culture to broader digital transformation processes (Wang & Zhang, 2025). Research on cybersecurity culture also highlights how security expectations can become embedded in everyday behavior through organizational practices (Alshaikh, 2020). A recent conceptual framework for SME cybersecurity assurance connects a cyber-aware culture with other organizational capabilities (Awolowo et al., 2026). Digital culture and cybersecurity culture are related but distinct: openness to digital experimentation may exist without security awareness. The proposed moderating role of digital culture is grounded in organizational norms of accountability and learning. However, the extent to which the measurement scale captures these specific dimensions remains a measurement limitation. For AI adoption (H10), a learning-oriented culture may encourage employees to report unexpected behavior, question unreliable outputs, and communicate problems with new workflows. This information may allow management to identify vulnerabilities and revise implementation practices before a failure becomes difficult to contain. In a firm where reporting problems is discouraged or where digital progress is judged only by adoption speed, similar AI use may produce less organizational learning. The predicted interaction therefore concerns the extent to which shared norms help transform AI-related experiences into resilience-building practices. Evidence on the governance-dependent returns of GenAI adoption (Hasani, 2026) reinforces the general importance of complementary organizational conditions, although ethical governance is not the same construct as digital culture.

*H10: Digital culture positively moderates the relationship between AI adoption and cybersecurity resilience.*

For DSI (H11), digital culture may determine whether knowledge acquired through collaboration becomes useful beyond the staff who participate directly. A culture that values constructive feedback can help firms incorporate external concerns about privacy, accessibility or service reliability into internal routines. It may also encourage staff to clarify responsibilities when different partners use shared digital resources. This learning process differs from the AI pathway: the information to be incorporated arises from interactions with external stakeholders rather than primarily from AI-supported workflows. An experimentation-oriented culture that rewards rapid collaboration but neglects security could instead amplify exposure. We expect the positive relationship between DSI and resilience to be stronger when the firm's digital culture facilitates responsible knowledge sharing and the revision of organizational practices. The precise scope of that expectation depends on the construct's operational definition.

*H11: Digital culture positively moderates the relationship between digital social innovation and cybersecurity resilience.*

### 2.10. Unit of analysis and outcome definition

The unit of analysis is the firm. Inclusive firm performance (reported as inclusive growth in the tables) is operationalized as a firm-level index capturing (i) participation and employment opportunities for underrepresented groups, (ii) wage equity and adoption of inclusive practices, and (iii) growth and resilience of revenues attributable to inclusive offerings. Items reflect manager-reported firm outcomes; no individual-level outcomes are analyzed. We use inclusive growth as the study's label for this multidimensional outcome, rather than a measure of changes in aggregate economic output or an independently observed rate of firm growth. The proposed dimensions need not improve together, and a favorable aggregate score cannot establish improvements in each component. Figure 1 presents the conceptual model.

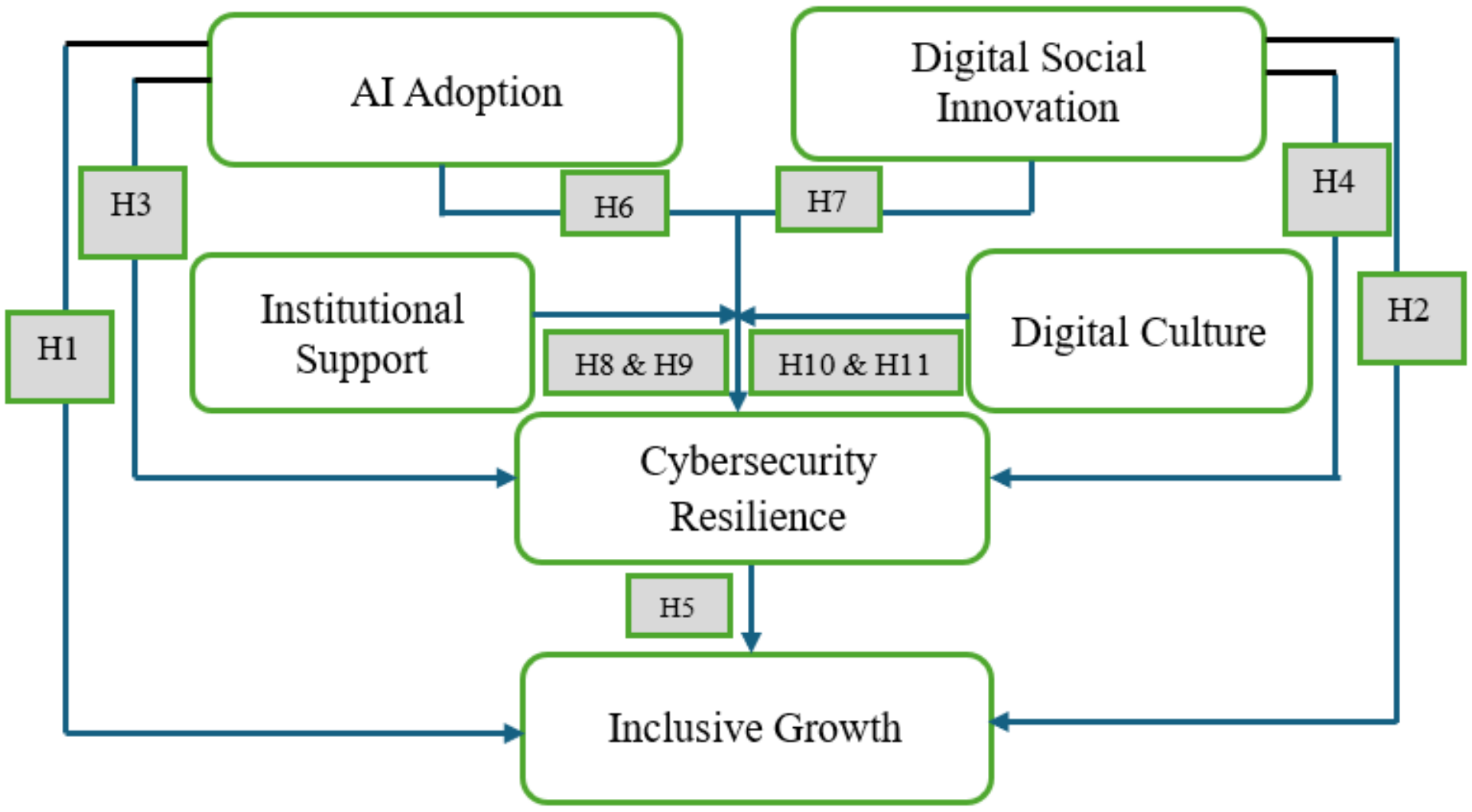

**Figure 1. Conceptual model.**

## 3. Research Design

### 3.1. Sample selection and data collection

This study examines Canadian women-led small and medium-sized enterprises (WSMEs) operating in digitally enabled or technology-intensive sectors (technology, services, and health). These sectors were selected because they are characterized by higher reliance on digital tools and data-driven processes, making AI adoption, digital social innovation (DSI), and cybersecurity resilience especially salient. The unit of analysis is the firm, and the primary informant was the woman owner (or co-owner), who is well positioned to report firm-level digital practices, ecosystem engagement, cybersecurity capability development, and inclusion-related outcomes.

#### Sampling approach and inclusion criteria

We used a purposive sampling strategy complemented by network-based convenience recruitment to reach WSMEs across Canada. Respondents were eligible if they:

1. self-identified as a woman entrepreneur;
2. owned or co-owned an SME registered in Canada; and
3. operated in one of the focal sectors (technology, services, or health).

#### Data collection procedure

Data were collected from July 2024 to November 2024 using a mixed-mode approach to improve coverage and reduce single-channel recruitment bias:

- Paper surveys distributed in person at entrepreneurship ecosystem events (e.g., accelerators/incubators and meetups);

- Postal invitations to WSMEs identified through publicly available business directories; and online invitations disseminated via entrepreneurial networks, accelerator programs, professional associations, and curated LinkedIn groups.

The survey introduction described the academic purpose of the study, emphasized voluntary participation, and assured confidentiality. Informed consent was obtained before participation (written consent for in-person paper surveys and electronic consent for online surveys via the first page of the questionnaire). The study involved human participants and was reported as reviewed and approved by the University of Guelph Research Ethics Board (REB). Sample characteristics are summarized in Table 1.

After screening for eligibility and completeness, 158 questionnaires were retained for analysis. Given the complexity of the hypothesized model, particularly the latent interactions, the adequacy of this sample should be assessed in relation to model identification, estimation stability, and statistical power. The number of invitations, responses received before screening, exclusion counts and the procedure for identifying duplicate firm responses are not reported.

**Table 1. Sample characteristics**

| Demographic Variable | Category | Percent (%) |
| --- | --- | --- |
| Age | 25-34 years old | 45.6 |
| | 35-44 years old | 32.3 |
| | 45 years old and above | 22.1 |
| Education | Bachelor | 48.1 |
| | Master | 36.7 |
| | Ph.D. | 15.2 |
| Business Sector | Tech | 40.5 |
| | Services | 33.5 |
| | Health | 26.0 |
| Years in Business | 1-3 years old | 29.1 |
| | 4-6 years old | 40.5 |
| | 7 years old and above | 30.4 |
| Firm Size | 1-5 employees | 60.8 |
| | 6-20 employees | 30.4 |
| | 21 employees and more | 8.9 |

### Common method bias (CMB)

To mitigate common method bias, the questionnaire emphasized anonymity or confidentiality and was designed to reduce evaluation apprehension and patterned responding. Harman’s single-factor test was also used; the first factor reportedly accounted for less than 38% of the variance. This diagnostic does not, by itself, rule out common method variance. Single-factor diagnostics are limited in their ability to detect method-related bias (Podsakoff et al., 2003).

## 3.2. Instrument development

The unit of analysis is the firm, and the survey was completed by women owners/co-owners (or owner-managers) who reported on firm-level digital practices, capability development, and inclusive performance outcomes. The questionnaire was developed with reference to existing literature and contextualized for women-led SMEs operating in Canada. Table 2 lists literature relevant to the theoretical context of each construct. These references should not be interpreted as verified sources of the questionnaire items. The absence of a documented item-to-source mapping limits assessment of measurement provenance and content validity. To enhance clarity and face validity, the questionnaire underwent a two-stage refinement process. First, domain experts with expertise in SME digitalization and cybersecurity reviewed the questionnaire. Second, a pilot study involving 12 women entrepreneurs assessed item clarity, interpretation, and completion time. Minor revisions were made based on their feedback to improve readability and minimize ambiguity. All constructs were measured using a 7-point Likert scale (1 = strongly disagree; 7 = strongly agree). The item counts are reported in Table 2.

**Table 2. Theoretical context and number of questionnaire items**

| Construct | Theoretical sources | Items |
| --- | --- | --- |
| AI adoption | Oliveira et al. (2014); Baabdullah et al. (2021) | 4 |
| Digital social innovation | Suseno & Abbott (2021); Qureshi et al. (2021) | 5 |
| Cybersecurity resilience | Carías et al. (2021); Hasani et al. (2023) | 5 |
| Inclusive growth | Bullough et al. (2022); Machado et al. (2023) | 4 |
| Institutional support | Rashid & Ratten (2020); Elam et al. (2019) | 4 |
| Digital culture | Leso et al. (2023); Proksch et al. (2024) | 4 |

## 3.3. Model estimation

The hypothesized model was estimated using covariance-based structural equation modeling (CB-SEM) in AMOS 26.0 with maximum likelihood (ML). The analysis proceeded in two stages. First, confirmatory factor analysis (CFA) assessed indicator reliability, internal consistency, and construct validity. Reported standardized factor loadings ranged from 0.70 to 0.89. Average variance extracted (AVE) ranged from 0.61 to 0.68, composite reliability (CR) from 0.85 to 0.91, and Cronbach’s $\alpha$ from 0.82 to 0.89. Discriminant validity was evaluated using the Fornell–Larcker criterion.

In the second stage, the reported structural analyses examined the hypothesized relationships among AI adoption, digital social innovation (DSI), cybersecurity resilience, and inclusive firm performance (inclusive growth), including the moderating roles of institutional support and digital culture (H1–H11). Exogenous constructs were allowed to covary, and each latent construct was scaled by fixing the first indicator loading to 1.0. Prior to model estimation, the data were screened for missing values and distributional assumptions. Missing data were handled using full information maximum likelihood (FIML). Bias-corrected bootstrapping with 5,000 resamples and 95% confidence intervals was reported for the mediation analysis; the conditional indirect-effect output is unavailable. Detailed information on missing-data patterns and the implementation of the bootstrap procedure was not available, limiting the reproducibility of these estimates. Latent interaction testing (H8–H11). The reported moderation procedure used a product-indicator specification in AMOS with grand-mean centering. Four interaction terms were examined as predictors of cybersecurity resilience: AI × institutional support, DSI × institutional support, AI × digital culture, and DSI × digital culture. Detailed product-indicator construction, coefficient scaling, moderator main effects, and simple-slope estimates and their uncertainty are not available. The available plots cannot establish that the displayed levels correspond to ±1 SD.

Mediation testing (H6–H7). The analysis was described as using bootstrapped indirect effects of AI adoption and DSI on inclusive growth via cybersecurity resilience. An indirect effect would be considered statistically significant if its bootstrapped confidence interval excluded zero. With moderation of the technology-to-resilience paths, conditional indirect effects at low, mean, and high levels of each moderator and the corresponding indices of moderated mediation are needed to evaluate the full model. These quantities are not separately available in the reported results. For a linear first-stage moderated mediation model, each conditional indirect effect is the product of the conditional predictor-to-resilience coefficient and the resilience-to-outcome coefficient. The index of moderated mediation for a given interaction is the product of that interaction coefficient and the resilience-to-outcome coefficient, assuming the relevant downstream path is not moderated (Hayes, 2015). Confidence intervals for these products must be obtained from the corresponding fitted model, not by combining coefficients from separate robustness models.

# 4. Empirical Analysis

## 4.1. Measurement model assessment

The reported CFA statistics indicate satisfactory internal consistency and convergent validity. As shown in Table 3, standardized factor loadings ranged from 0.70 to 0.89, Cronbach’s alpha from 0.82 to 0.89, composite reliability from 0.85 to 0.91, and AVE from 0.61 to 0.68. The Fornell–Larcker criterion was satisfied according to the reported matrix (Table 4). These results do not substitute for reporting the fit of the measurement model or item-level estimates. The Fornell–Larcker assessment compares the square roots of AVE with interconstruct correlations (Fornell & Larcker, 1981). It is an initial check, not definitive evidence of measurement distinctiveness.

**Table 3. Reliability and convergent validity statistics (CFA)**

| Construct | Items | Loadings range | AVE | CR | Cronbach's Alpha |
| --- | --- | --- | --- | --- | --- |
| AI Adoption | 4 | 0.74- 0.85 | 0.62 | 0.86 | 0.84 |
| Digital Social Innovation (DSI) | 5 | 0.71- 0.88 | 0.65 | 0.88 | 0.87 |
| Cybersecurity Resilience | 5 | 0.76- 0.89 | 0.68 | 0.91 | 0.89 |
| Inclusive Growth | 4 | 0.73-0.86 | 0.64 | 0.87 | 0.85 |
| Institutional Support | 4 | 0.70-0.82 | 0.61 | 0.85 | 0.82 |
| Digital Culture | 4 | 0.72-0.84 | 0.63 | 0.86 | 0.83 |

**Table 4. Discriminant validity (Fornell–Larcker)**

| Variable | AI | DSI | IS | DC | CSR | IG |
| --- | --- | --- | --- | --- | --- | --- |
| AI Adoption | 0.79 | | | | | |
| DSI | 0.59 | 0.81 | | | | |
| Institutional Support | 0.48 | 0.51 | 0.78 | | | |
| Digital Culture | 0.52 | 0.49 | 0.53 | 0.79 | | |
| Cybersecurity Resilience | 0.61 | 0.63 | 0.55 | 0.56 | 0.82 | |
| Inclusive Growth | 0.31 | 0.51 | 0.36 | 0.32 | 0.73 | 0.80 |

## 4.2 Descriptive statistics and correlations

Table 5 presents the correlation matrix. Correlations are in the expected direction and statistically significant. The strongest association is between cybersecurity resilience and inclusive growth ($r = 0.730$, $p < 0.01$), while the weakest is between AI adoption and inclusive growth ($r = 0.310$, $p < 0.01$).

**Table 5. Correlation matrix**

| Variable | AI | DSI | IS | DC | CSR | IG |
|---|---|---|---|---|---|---|
| AI Adoption | 1 | | | | | |
| DSI | 0.590** | 1 | | | | |
| Institutional Support | 0.480** | 0.510** | 1 | | | |
| Digital Culture | 0.520** | 0.490** | 0.530** | 1 | | |
| Cybersecurity Resilience | 0.610** | 0.630** | 0.550** | 0.560** | 1 | |
| Inclusive Growth | 0.310** | 0.510** | 0.360** | 0.320** | 0.730** | 1 |

Note: ** $p < 0.01$ (two-tailed).

A supplementary algebraic check using the rounded correlations in Table 5 illustrates why the separate positive coefficients should not be treated as simultaneous structural effects. Assuming the entries are correlations of the same standardized variables, regressing inclusive growth on AI adoption and DSI gives approximate standardized coefficients of 0.014 and 0.502, respectively. Including cybersecurity resilience gives coefficients of −0.273 for AI adoption, 0.176 for DSI, and 0.786 for resilience ($R^2 \approx 0.579$). These values are obtained by solving $Rxx\beta = rxy$ from the reported matrix. They are a correlation-based descriptive diagnostic, not a re-estimation of the latent-variable model, and no inferential tests or mediation conclusions are drawn from them. The sign change warrants checking the joint structural estimates and possible shared variance or suppression.

## 4.3 Structural model fit

Table 6 presents the reported structural model fit indices: $\chi^2/df = 2.416$, RMSEA = 0.061, IFI = 0.974, TLI = 0.912, GFI = 0.926, and PGFI = 0.582. NFI = 0.869 is below the conventional 0.90 benchmark. The reported RMSEA is inconsistent with the conventional unadjusted calculation based on $\chi^2 = 372.184$, $df = 154$, and $N = 158$, which yields approximately 0.095. The original figures are retained in Table 6; without the corresponding estimation output, the discrepancy cannot be resolved and overall model fit cannot be confidently characterized as adequate.

**Table 6. Structural model fit indices (as reported)**

| Model | $\chi^2$ | df | $\chi^2/df$ | RMSEA | GFI | NFI | IFI | TLI | PGFI | SRMR | CFI |
|---|---|---|---|---|---|---|---|---|---|---|---|
| Accepted criterion | - | - | ≤3 | ≤0.08 | ≥0.90 | ≥0.90 | ≥0.90 | ≥0.90 | ≥0.50 | <0.08 | ≥0.90 |
| SEM | 372.184 | 154 | 2.416 | 0.061 | 0.926 | 0.869 | 0.974 | 0.912 | 0.582 | 0.06 | 0.97 |

Note: The RMSEA is retained as originally reported; the conventional calculation from the reported $\chi^2$, degrees of freedom, and sample size is approximately 0.095. Using the usual unadjusted formula, $RMSEA = \sqrt{[(\chi^2 - df)/(df \times (N - 1))]} = 0.094995$. The reported 0.061 is not reproduced by these inputs. It is not possible to determine which input or statistic is incorrect without the original output.

## 4.4. Structural model assessment and hypothesis testing

The positive correlations in Table 5 motivate examination of the proposed relationships but do not establish mediation. Table 7 presents the reported direct-effect robustness checks. AI adoption was positively associated with inclusive growth (H1) and cybersecurity resilience (H3). DSI was positively associated with inclusive growth (H2) and cybersecurity resilience (H4), and cybersecurity resilience was positively associated with inclusive growth (H5). These coefficients are consistent with the hypothesized directions. The table presents separate models; full simultaneous structural estimates are needed to assess the direct paths in the integrated model.

**Table 7. Direct effects (robustness checks)**

| Models | Model 1.1 | Model 1.2 | Model 2.1 | Model 2.2 | Model 3 |
| --- | --- | --- | --- | --- | --- |
| Independent Variables<br><br>Dependent Variable | AI adoption | (DSI) | AI adoption | (DSI) | Cybersecurity Resilience |
| Cybersecurity Resilience | - | - | 0.364** | 0.404** | - |
| Inclusive Growth | 0.310** | 0.387** | - | - | 0.651*** |
| R2 | — | — | — | — | — |
| Adjusted R2 | — | — | — | — | — |
| F | — | — | — | — | — |

Note: *** indicates $p < 0.001$, and ** indicates $p < 0.005$ (as reported). Dashes indicate unreported or inapplicable statistics rather than zero estimates. Coefficient standardization, standard errors, and model-specific sample sizes are not reported.

Mediation (H6–H7). The analysis was described as using 5,000 bootstrap resamples to examine the indirect relationships through cybersecurity resilience. Table 8 retains the reported mediation-related coefficients. The table does not identify explicit indirect-effect estimates or their confidence intervals, so it cannot establish statistical mediation on its own. The original model output is required to evaluate H6–H7 and distinguish direct, indirect, and total effects.

**Table 8. Mediation robustness: cybersecurity resilience as mediator**

| Models | Model 4.1 | Model 4.2 |
| --- | --- | --- |
| Independent Variables<br><br>Dependent Variable | AI adoption | Digital Social Innovation (DSI) |
| Cybersecurity Resilience | 0.173*** | 0.232*** |
| Inclusive Growth | 0.298*** | 0.345*** |
| R2 | — | — |
| Adjusted R2 | — | — |
| F | — | — |

Note: *** indicates $p < 0.001$, and ** indicates $p < 0.005$ (as reported). The rows are not explicitly identified as a, b, $c'$ or ab estimates; the coefficients cannot be relabeled as indirect effects or used to reconstruct confidence intervals.

Moderation (H8–H11). Table 9 reports positive interaction coefficients for institutional support and digital culture, consistent with the predicted direction of moderation. Figures 2–4 show the available interaction graphics for H8–H10. The DSI × digital culture interaction (H11) is reported numerically in Table 9; its corresponding plot is unavailable because the previously reported graphic duplicated Figure 4. Interpretation is limited by the absence of moderator main effects, uncertainty intervals, and simple-slope estimates, and by the unspecified prediction scale. Conditional indirect effects and indices of moderated mediation are not reported separately.

**Table 9. Moderation effects: institutional support and digital culture**

| Models | Model 4.1 | Model 4.2 | Model 5.1 | Model 5.2 |
| --- | --- | --- | --- | --- |
| Dependent variable | Cybersecurity Resilience | | | |
| Independent variable | | | | |
| AI adoption | 0.288*** | 0.483*** | 0.372*** | 0.181*** |
| Digital Social Innovation (DSI) | 0.121** | 0.317*** | 0.264*** | 0.321*** |
| AI adoption* Institutional support | 0.108** | - | - | - |
| DSI* Institutional support | - | 0.135** | - | - |
| AI adoption* Digital culture | - | - | 0.213*** | - |
| DSI* Digital culture | - | - | - | 0.189*** |
| R2 | — | — | — | — |
| Adjusted R2 | — | — | — | — |
| F | — | — | — | — |

Note: *** indicates $p < 0.001$, and ** indicates $p < 0.005$ (as reported). The four interaction estimates are reported separately. Their joint-model estimates, moderator main effects, and confidence intervals are unavailable; positive interaction coefficients do not alone establish moderated mediation.

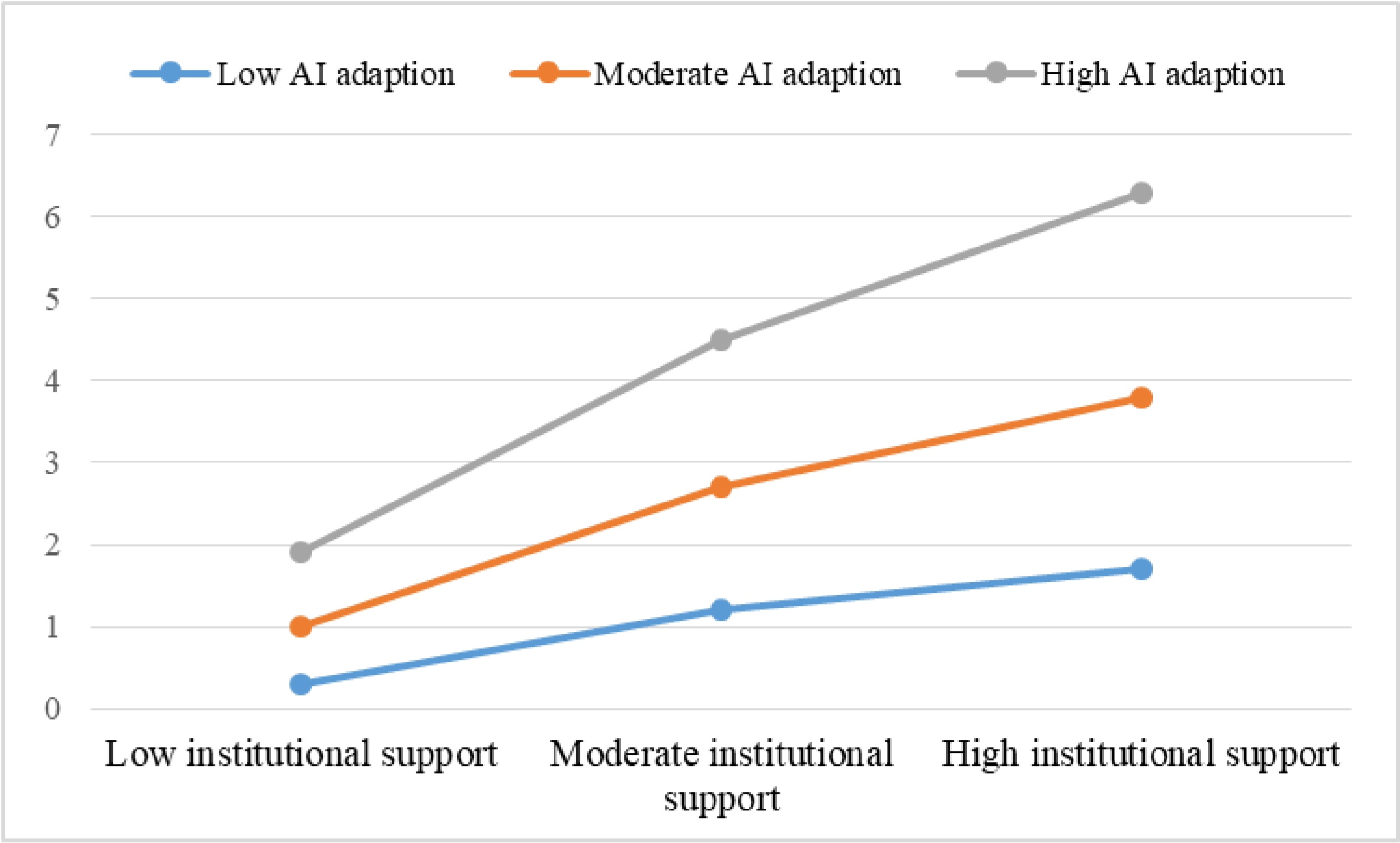

**Figure 2. Institutional support as a moderator of the relationship between AI adoption and cybersecurity resilience.**

Note: The vertical axis denotes cybersecurity resilience; the prediction scale and uncertainty intervals are not specified in the reported results.

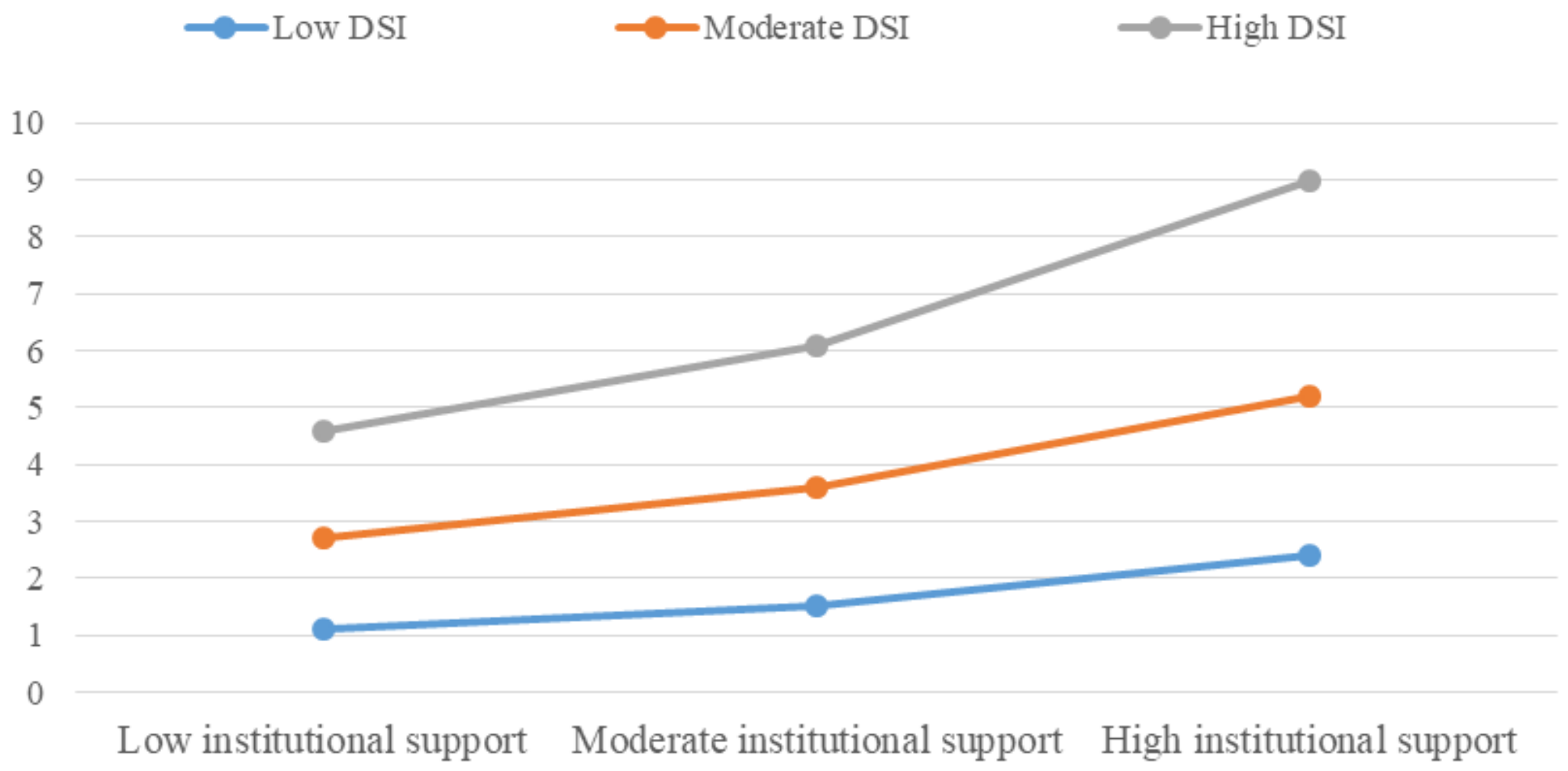

**Figure 3. Institutional support as a moderator of the relationship between digital social innovation and cybersecurity resilience.**

Note: The vertical axis denotes cybersecurity resilience; the prediction scale and uncertainty intervals are not specified in the reported results.

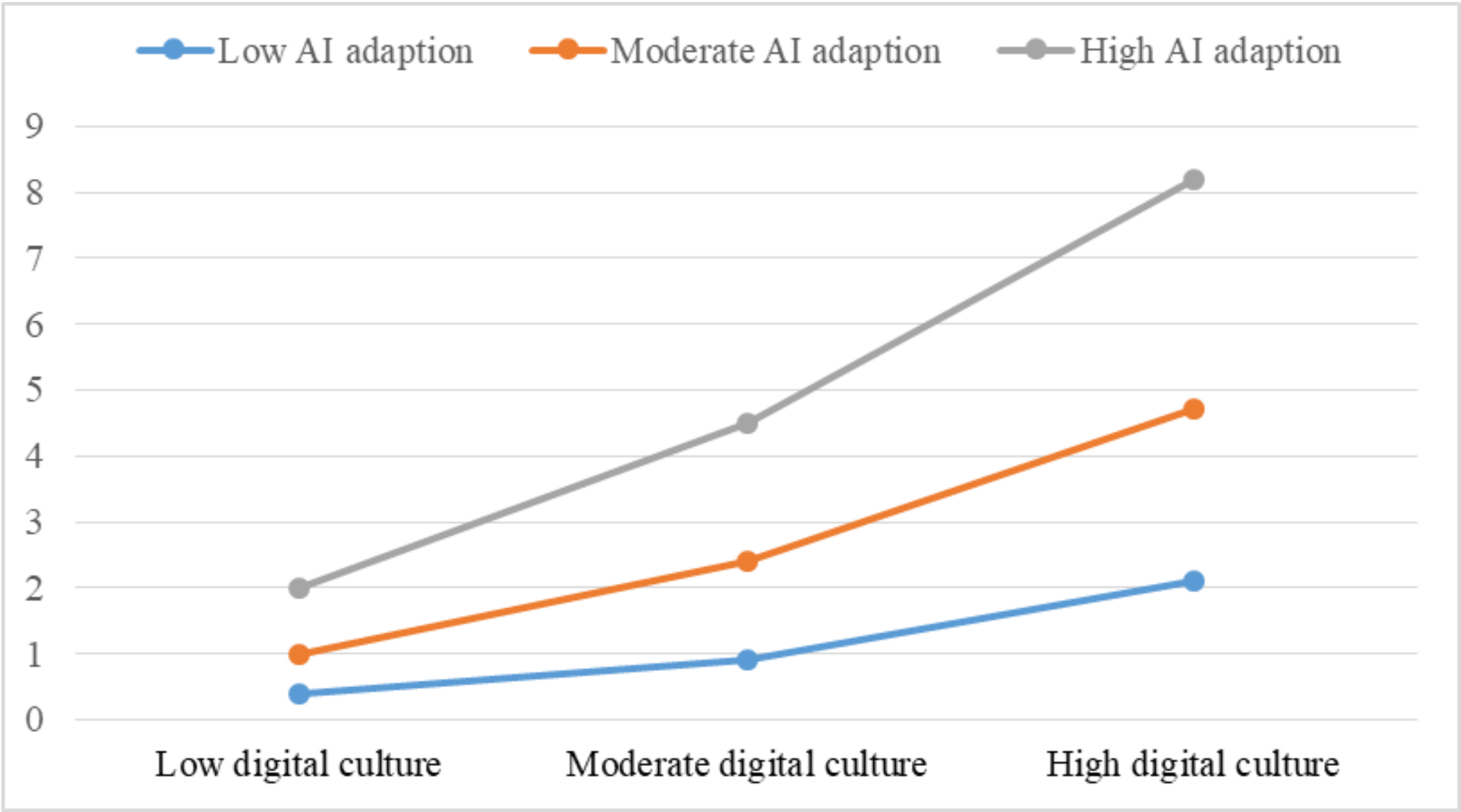

**Figure 4. Digital culture as a moderator of the relationship between AI adoption and cybersecurity resilience.**

Note: The vertical axis denotes cybersecurity resilience; the prediction scale and uncertainty intervals are not specified in the reported results.

## 5. Discussion and conclusion

### 5.1. Research Findings

Drawing on the Technology–Organization–Environment (TOE) framework and UTAUT to situate digitalization conditions, and on dynamic capabilities theory to explain post-adoption value creation, this study examines a moderated-mediation model linking AI adoption and digital social innovation (DSI) with inclusive growth among Canadian women-led SMEs. The model positions cybersecurity resilience as a potential conversion capability that protects continuity and trust, while institutional support and digital culture may shape the technology-to-resilience pathway.

AI adoption is positively associated with inclusive growth (H1) in the reported direct-effect checks. AI-enabled automation, analytics, and decision support may help women-led SMEs expand operations and widen access to opportunities, including employment and participation outcomes aligned with inclusive performance. Such mechanisms remain plausible explanations rather than independently observed changes in this study. DSI exhibits a positive association with inclusive growth (H2). Digitally enabled collaboration, including platform participation, co-creation, and community-driven innovation, may generate social and economic returns. For women-led SMEs facing network and resource constraints, DSI may expand access to knowledge, partners, and market legitimacy. The reported estimates are consistent with positive associations between AI adoption and DSI and cybersecurity resilience (H3–H4). Improved detection, response routines, organizational learning, and shared security practices offer plausible explanations for these relationships, although the study does not establish the temporal sequence of capability development.

Cybersecurity resilience is positively associated with inclusive growth (H5). This relationship is central to the proposed theoretical contribution. Resilience may stabilize digital value creation by reducing disruption, protecting customer trust, and sustaining reliable operations, helping women-led SMEs pursue scalable and equitable outcomes. The reported mediation-related coefficients do not identify the indirect effects through cybersecurity resilience (H6–H7). Without explicit indirect-effect estimates and bootstrap confidence intervals, these hypotheses cannot be evaluated. The proposed conversion mechanism therefore remains a theoretically grounded interpretation requiring fuller statistical evidence. Positive interaction coefficients suggest that institutional support and digital culture may strengthen the relationships between AI adoption or DSI and cybersecurity resilience (H8–H11). Grants, advisory services, and shared resources may reduce capability barriers, while learning-oriented and security-conscious routines may support technology assimilation. These interpretations remain conditional on verification of the complete interaction models and predicted-value plots. Taken together, the reported associations suggest that cybersecurity resilience merits attention as a potential link between digital transformation and inclusive outcomes in resource-constrained entrepreneurial settings. The study does not establish causal ordering or fully quantify the conditional indirect pathways.

## 5.2. Theoretical Contributions

This study advances theory by repositioning cybersecurity resilience from a peripheral “defensive” function to a dynamic conversion capability through which women-led SMEs (WSMEs) convert digital initiatives into durable, equity-aligned performance. Framed within the sensing–seizing–transforming logic of dynamic capabilities, resilience is theorized as the organizational capacity that stabilizes digital value realization under uncertainty—mitigating disruptions that would otherwise erode the inclusive benefits of AI and digital social innovation (DSI). This reconceptualization directly addresses the “digital conversion gap” in resource-constrained firms: digital adoption does not automatically yield sustainable outcomes when cyber risk interrupts continuity and trust.

Second, the study contributes to the technology adoption literature by shifting emphasis from whether firms adopt technology to how they appropriate value after adoption. TOE and UTAUT provide contextual foundations, while the proposed model focuses on the role of resilience in linking AI and DSI to inclusive growth. The reported associations provide preliminary empirical motivation for this mechanism, although establishing it requires complete indirect-effect estimates and stronger temporal evidence. Third, the study theorizes external and internal boundary conditions that may shape the conversion mechanism. The reported interaction coefficients are consistent with the proposition that institutional support and digital culture strengthen technology-to-resilience relationships. This extends the dynamic capabilities argument by specifying contextual conditions that may matter for capability formation in small firms, where managerial bandwidth, cyber expertise, and slack resources are constrained. Fourth, the study expands the outcome space in information systems and digital entrepreneurship research by foregrounding inclusive firm performance as a firm-level outcome of digital strategy. In addition to conventional productivity or efficiency outcomes, the proposed index captures equity-aligned outcomes relevant to competitiveness, legitimacy, and governance. The reported multi-item measurement statistics provide a basis for future replication and cross-context assessment, subject to full item-level documentation and validation.

## 5.3. Managerial and policy implications

### Implications for managers (WSMEs and SME leaders)

The findings suggest that cybersecurity resilience should be managed as a conversion investment—planned, resourced, and governed alongside AI and DSI initiatives—rather than treated as an after-the-fact compliance task. Managers can operationalize this in three practical ways. First, embed security into digital project governance by assigning clear ownership (e.g., a responsible lead for security-by-design), setting minimum security gates for AI/DSI deployments, and ensuring vendor/third-party risks are explicitly reviewed. Second, institutionalize incident-to-learning loops—such as tabletop exercises, playbooks, and post-incident reviews—so that cyber events translate into updated controls, improved data pipelines, and refined operational routines. Third, invest in digital culture: normalize experimentation with accountability (traceability of model and data lineage), reinforce security hygiene as part of daily work, and provide targeted role-based upskilling so employees can adopt AI/DSI tools confidently and securely. To keep actions measurable, managers should track a compact dashboard that links digital spend to conversion and inclusion, including: mean time to detect/respond, percentage of AI/DSI releases passing a security review, frequency of backup and recovery tests, customer trust/retention signals, and inclusive performance indicators (e.g., participation, wage-equity practices, and growth attributable to inclusive offerings). This ensures resilience-building remains tied to the outcomes leaders claim digital transformation will deliver.

### Implications for policymakers and ecosystem actors

For policymakers and ecosystem builders, the proposed mechanism and reported associations motivate consideration of institutional scaffolding that lowers fixed costs and capability barriers for WSMEs. High-leverage instruments include targeted micro-grants for security controls and training, subsidized risk assessments, and pooled/shared services (e.g., regional SOC/CSIRT models, vetted vendor frameworks, shared procurement). Because compliance demands can disproportionately burden smaller firms, lightweight templates and stepwise standards aligned with SME capacity can improve baseline resilience without crowding out innovation. Public procurement can further incentivize resilience-by-design by embedding security requirements and verification into contracts with vendors serving SMEs—creating market demand for secure digital offerings.

Taken together, the proposed implications suggest that inclusive digital growth in WSMEs may depend on access to AI and DSI as well as the conditions that make resilience affordable and usable. Whether particular policy interventions improve inclusive outcomes through cybersecurity resilience remains an empirical question.

### 5.4. Limitations and Directions for Future Research

This study has several limitations that also open productive avenues for future research. First, the data are cross-sectional and based on manager reports collected between July and November 2024, which limits causal inference and the ability to establish temporal ordering in the proposed conversion mechanism (AI/DSI → cybersecurity resilience → inclusive growth). Future studies should employ longitudinal designs—including cross-lagged panel models, latent change models, or event-based designs—to capture how resilience develops over time and how cyber incidents accelerate or disrupt conversion trajectories.

Second, the study relies on single-informant, firm-level self-reports. Although this is consistent with the unit of analysis, common-method variance and perceptual bias remain possible. Future work can strengthen inference through multi-source and mixed-measurement designs, pairing survey measures with objective or archival indicators such as mean time to detect/respond (MTTD/MTTR), incident frequency and severity, patch latency, audit outcomes, and HR metrics relevant to inclusive performance (e.g., participation indicators and wage-equity dashboards). Methodologically, time separation, marker variables, and latent common-method factor approaches can be used to further assess potential bias. Additional reporting limitations include inconsistent structural fit statistics, incomplete direct and indirect-effect estimates, and the absence of a valid interaction plot for H11. These issues constrain evaluation of the full moderated-mediation model. The reported coefficients and three distinct interaction graphics are retained without imputing unavailable model estimates. A further concern is the discrepancy between the separate direct-effect checks and the correlation-based joint association diagnostic in Section 4.2. The original measurement and structural output is necessary to adjudicate these differences. The instrument sources and final questionnaire wording also require reconciliation before the construct-level interpretation can be considered complete.

Third, the sampling frame—Canadian women-led SMEs in technology, services, and health recruited via purposive and network-based approaches—may limit generalizability. Replication using probability-based sampling where feasible, inclusion of additional sectors (e.g., manufacturing, agri-food), and comparative studies across countries with different regulatory and ecosystem environments would provide a stronger test of external validity and boundary conditions. Relatedly, future research should evaluate measurement invariance across contexts (sector, region, firm size, maturity) to ensure construct comparability. Fourth, although institutional support and digital culture capture salient external and internal enablers, other organizational and ecosystem conditions may shape the resilience “premium.” Future studies could incorporate factors such as governance clarity across security/data/product functions, vendor and cloud dependence, cyber insurance, cybersecurity training intensity, and data/ML operations quality. In addition, investigating nonlinear or threshold effects (e.g., minimum viable resilience) and employing configurational approaches (e.g., fsQCA) could reveal equifinal pathways through which SMEs achieve robust conversion and inclusive outcomes.

Finally, this study emphasizes post-adoption value appropriation rather than adoption sequencing. An important agenda for future research is to examine how firms stage investments in AI/DSI and resilience over time and whether targeted ecosystem interventions (e.g., micro-grants, pooled/shared security services) causally improve conversion efficiency. Quasi-experimental designs—including natural experiments, difference-in-differences, and regression discontinuity—are particularly promising for generating actionable evidence on policy effectiveness.

## 5.5. Concluding remarks

Digital adoption does not automatically translate into digital value. For women-led SMEs facing resource constraints, cybersecurity resilience may help protect continuity, sustain trust, and support durable, equity-aligned outcomes from AI and digital social innovation. The reported evidence is consistent with this view and suggests that institutional support and security-oriented digital culture merit further examination. Longitudinal evidence and complete reporting of the conditional indirect effects are needed to determine whether resilience operates as the proposed conversion mechanism. The practical implication is that access to digital technologies should be accompanied by attention to the affordability and organizational integration of resilience capabilities.

## Declarations

Generative AI disclosure. ChatGPT was used to assist with manuscript preparation, editing, and supplementary analytical checks. The author takes full responsibility for the content and conclusions of this study.